\documentclass[11pt]{article}
\pdfoutput=1
\usepackage{jcapmod}
\usepackage{shorthand}
\usepackage{mathtools}
\usepackage{booktabs}
\usepackage[english]{babel}
\usepackage{amsmath,amssymb,amsbsy,amstext, amsthm, simplewick, amsfonts}
\usepackage{hyperref}
\usepackage{graphicx}
\usepackage[small]{caption}
\usepackage{siunitx}
\usepackage{upgreek}
\usepackage{framed}
\usepackage{wrapfig}
\usepackage{multirow}
\usepackage{bbm}
\usepackage[svgnames,dvipsnames,x11names]{xcolor}
\usepackage[utf8x]{inputenc}
\usepackage{selinput}
\usepackage{bm}
\usepackage{float}
\usepackage{geometry}
\usepackage{hyperref}
\usepackage{yfonts}
\usepackage{caption}
\usepackage{subcaption}
\usepackage{sidecap}
\usepackage{longtable}
\usepackage{anyfontsize}
\usepackage{dsfont}
\usepackage{tikz}
\usetikzlibrary{arrows.meta}
\newcommand{\Mpl}{M_{\mathrm{Pl}}}
\newcommand{\SP}{\mathrm{SP}}
\newcommand{\dd}{\mathrm{d}}
\newcommand{\ii}{\mathrm{i}}

\DeclareMathOperator{\Imag}{Im}

\usepackage[framemethod=default]{mdframed}
\newmdenv[skipabove=7pt,
skipbelow=7pt,
rightline=false,
leftline=false,
topline=false,
bottomline=false,
backgroundcolor=gray!10,
linecolor=gray,
innerleftmargin=5pt,
innerrightmargin=5pt,
innertopmargin=5pt,
innerbottommargin=5pt,
leftmargin=0cm,
rightmargin=0cm,
linewidth=4pt]{eBox}
\newmdenv[skipabove=7pt,
skipbelow=7pt,
rightline=false,
leftline=false,
topline=false,
bottomline=false,
backgroundcolor=gray!10,
linecolor=gray,
innerleftmargin=5pt,
innerrightmargin=5pt,
innertopmargin=-5pt,
innerbottommargin=5pt,
leftmargin=0cm,
rightmargin=0cm,
linewidth=4pt]{eBox2}

\definecolor{blue3}{RGB}{31, 119, 180}
\definecolor{red3}{RGB}{	214, 39, 40}
\definecolor{orange3}{RGB}{255, 127, 14}
\definecolor{green3}{RGB}{44, 160, 44}
\definecolor{repBlue}{RGB}{31, 119, 180}
\definecolor{repRed}{RGB}{	214, 39, 40}
\definecolor{repGreen}{RGB}{44, 160, 44}

\renewcommand{\(}{\left(}
\renewcommand{\)}{\right)}
\renewcommand{\[}{\left[}

\def\be{\begin{equation}}
\def\ee{\end{equation}}
\newcommand{\bea}{\begin{eqnarray}}
\newcommand{\eea}{\end{eqnarray}}

\usepackage{colortbl}
\definecolor{lightgreen}{cmyk}{0.2, 0, 0.2, 0.2}
\definecolor{lightgray}{cmyk}{0.1,0.2,0,0.1}
\definecolor{lightgray2}{cmyk}{0.1,0.1,0,0.1}

\makeatletter
\newlength{\apb@width}
\newcommand{\autoparbox}[2][c]{\settowidth{\apb@width}{#2}\parbox[#1]{\apb@width}{#2}}

\makeatother


\def\beq{\begin{equation}}
\def\eeq{\end{equation}}

\newcommand{\mpl}{M_{\rm Pl}}

\allowdisplaybreaks[1]
\begin{document}

\begin{center}
{\fontsize{15}{16} \bf  A KSW Bound on Quantum Field Theory in de Sitter 
}\\[15pt]
\end{center}

\vskip 10pt

\begin{center}
\noindent
{\fontsize{12}{16}\selectfont Dong-Gang Wang$^{~\dagger,~\ddagger}$}
\end{center}

\begin{center}
  \vskip8pt
{$^\dagger$ \fontsize{12}{18}\it Institute for Advanced Study and Department of Physics\\ Hong Kong University of Science and Technology,
Clear Water Bay, Hong Kong, China}\\
{$^\ddagger$ \fontsize{12}{18}\it Department of Applied Mathematics and Theoretical Physics,\\ University of Cambridge,
Wilberforce Road, Cambridge, CB3 0WA, UK}
\end{center}

\vspace{0.4cm}
{\bf Abstract} : Quantum field theory in de Sitter spacetime plays a central role in modern studies of theoretical cosmology. It is normally formulated in terms of a field-theoretic wavefunctional in the fixed background, with dynamical gravity turned off. In this paper, we will investigate how this QFT wavefunction is deduced from the gravitational path integral, and reexamine the assumptions underlying the Hartle–Hawking prescription for Euclidean state preparation. Focusing on a simple case study, we will derive an analytic description of the corresponding no-boundary instanton. Counterintuitively, even in the spectator limit where the vacuum energy is much more dominant than the energy of quantum fields, the small but complex corrections to the dS metric can lead to non-negligible consequences. Applying the Kontsevich–Segal–Witten (KSW) criterion, we find a new bound on the size of the zero-mode and the duration of dS expansion.
Our result shows that gravitational backreactions kick in much earlier than expected and an infinitely long Hartle-Hawking saddle may not be allowed.

\noindent

\newpage

\section{Two Wave Functions in Cosmology}

In recent years, significant progress has been achieved in the studies of quantum field theory (QFT) in cosmological backgrounds. One key object of interest here is the {\it field-theoretic wavefunction}~\cite{Maldacena:2002vr,Harlow:2011ke,Anninos:2014lwa}. For the fixed de Sitter (dS) spacetime, we normally take its flat slicing and define this wavefunction as the transition amplitude from the Bunch–Davies (BD) vacuum in the infinite past to the future boundary field configuration at $t_0$
\begin{equation}
\Psi_{\mathrm{QFT}}[\bar\phi;t_0]\equiv \langle\bar\phi; t_0 |\mathrm{BD}\rangle
=\int_{\substack{\phi(t_0)=\bar\phi\\\phi(t\to-\infty)=0}}
\mathcal{D}\phi\ e^{\ii S_{\mathrm{QFT}}[\phi]} ,
\end{equation}
where an $i\epsilon$-prescription is used to set up the BD vacuum in the infinite past. As shown in recent studies \cite{Arkani-Hamed:2017fdk,Gorbenko:2019rza,Baumann:2020dch,Cespedes:2020xqq,Goodhew:2020hob,Melville:2021lst,Goodhew:2021oqg,Baumann:2021fxj,Jazayeri:2021fvk,Celoria:2021vjw,Wang:2022eop,Stefanyszyn:2023qov,Cespedes:2023aal,Bzowski:2023nef,Goodhew:2024eup}, on various aspects, this formalism is a convenient description of quantum fields in dS with negligible gravitational backreactions.

Meanwhile, there is a more ambitious wavefunction in cosmology –– the {\it Wave Function of the Universe} (WFU), which is expected to contain everything, including both quantum fields and dynamical gravity.
It can be formulated as a gravitational path integral that sums over all the possible spacetime geometries and matter field configurations \cite{Hartle:1983ai}
\begin{equation}
\Psi_{\mathrm{WFU}}[h_{ij},\bar\phi]
=\int
\mathcal{D}g_{\mu\nu}\,\mathcal{D}\phi\ e^{\ii S_{\rm EH}[g_{\mu\nu}]+\ii S_{\rm QFT}[g_{\mu\nu},\phi]}~,
\end{equation}
where we have taken a spacelike hypersurface with three-metric $h_{ij}$ and $\bar\phi$ as the future boundary of evaluation.
This is the central object in the studies of quantum cosmology (see reviews in \cite{Halliwell:1989myn,Lehners:2023yrj,Maldacena:2024uhs,Lehners:2026lcf}).
A leading choice for the initial condition is the no-boundary proposal \cite{Hartle:1983ai}, which says that in the sum of histories, we should select the compact Euclidean geometries in the past.

The two constructions can be related via the semi-classical approximation if we focus on the (quasi-)dS spacetime, as first shown by Halliwell and Hawking \cite{Halliwell:1984eu}. The idea is to take $G_N\rightarrow 0$, and then with a positive cosmological constant we find the saddle-point solution, or the no-boundary instanton.
It fixes the spacetime with the Hartle–Hawking (HH) geometry, where the Lorentzian phase is the expanding branch of the global dS, and the Euclidean stage is given by the hemisphere of $S^4$. 
For quantum fields on this fixed spacetime, the Hartle–Hawking state is the Euclidean preparation given by the regularity condition at the South Pole, which leads to the QFT wavefunction $\Psi_{\rm HH}$. Next, by taking the late-time limit, $\Psi_{\rm HH}$ becomes equivalent to the Bunch–Davies wavefunction defined in the flat slicing.
Thus, we have
\begin{equation} \label{relation}
\Psi_{\mathrm{WFU}}\sim e^{\ii S_{\rm NB}} \Psi_{\rm HH} \xrightarrow{t\rightarrow \infty} e^{i S_{\rm NB}} \Psi_{\mathrm{BD}}~.
\end{equation}

In this paper, we shall reexamine the underlying assumptions in the above derivation, and look into the consequences of complex spacetime metrics in the no-boundary instanton.
Studies on complex geometries in the no-boundary proposal have been focused on the context of cosmic inflation \cite{Halliwell:1989dy,Hartle:2008ng,Janssen:2020pii}. In particular, the Kontsevich–Segal–Witten (KSW) criterion \cite{Kontsevich:2021dmb,Witten:2021nzp} has been recently proposed for the allowability of complex geometries, and later applied to constrain slow-roll inflation models \cite{Lehners:2021mah,Hertog:2023vot,Lehners:2023pcn,Maldacena:2024uhs,Janssen:2024vjn}.
Based on the previous works, we shall move to ask the question about the definition of QFT in dS spacetime.

Our working assumption is that the gravitational path integral is the appropriate approach to include dynamical gravity
and the HH prescription provides the Euclidean preparation of the QFT initial state in dS.
Then, the question that we will try to address here is: 
\vskip 6pt
{\centering \it  
What is the regime of validity for QFT in dS? \par}
\vskip 6pt
Specifically, we will focus on a simple case study of massive scalar field in the HH geometry and derive the complex instanton solution. Then we will
apply the KSW criterion to assess when this saddle  becomes disallowed. 
We shall work in the situation where the quantum field energy is much smaller than the vacuum energy of dS. Naively, one expects that the scalar is a spectator and the treatment of QFT in dS would be valid. However, surprisingly, the small but complex corrections from gravitational backreactions become significant and can endanger the convergence of the QFT path integral.
This analysis leads to a new bound on the duration of dS and the field strength of scalar zero-mode, which is more restrictive than expected.

\section{A No-Boundary Instanton}

\begin{figure}[H]
\centering\includegraphics[width=0.6\linewidth]{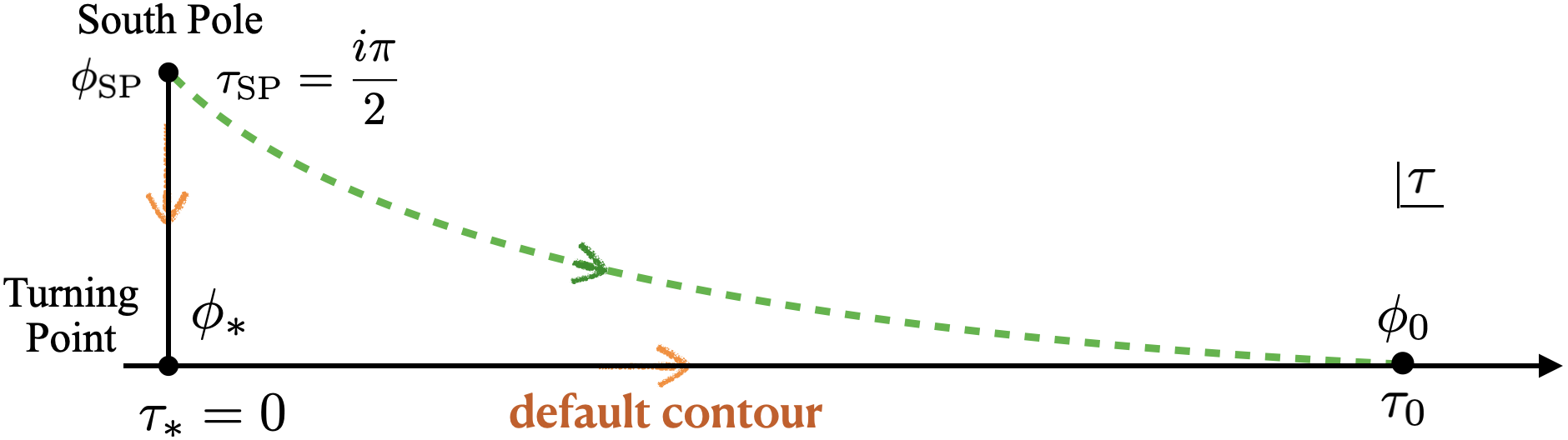}
\caption{Complex time contour with three important times and the corresponding field values.}\label{fig:time-contour}
\end{figure}

We start with the global dS metric 
\begin{equation} \label{dSmetric}
    {\rm d}s^2 =\frac{1}{H^2}\left[-{\rm d}\tau^2+\cosh^2{\tau}~{\rm d}\Omega_3^2\right] ,
\end{equation}
with the radius $1/H$ and a rescaled cosmic time $\tau\equiv Ht$. 
For the no-boundary geometry, $\tau$ is a complex variable in general. The Universe starts in the Euclidean phase from the South Pole of a $S_4$ ($\tau_{\SP}=i\pi/2$), and then transits to the Lorentzian expansion until the future boundary $\tau_0\gg1$. There can be various trajectories in the complex time plane connecting $\tau_{\rm SP}$ to $\tau_0$, such as the green dashed curve in Figure \ref{fig:time-contour}. Because of Cauchy's theorem, the choices are irrelevant, as long as there is no singularity or branch point in the complex time plane.
For convenience, we focus on a default contour that goes from the South Pole to the equator of the Euclidean sphere (or the turning point $\tau_*=0$) and then runs along the real time axis, as shown in Figure \ref{fig:time-contour}.

For QFT, we consider
a massive scalar in this HH geometry.
The action is given by
\begin{equation}
S= \int d^4x \sqrt{-g}\left[- \frac12 g^{\mu\nu}\partial_\mu\phi\partial_\nu\phi - {V_0}-V(\phi) \right],
\end{equation}
where $V_0 = 3\mpl^2H^2$ is the vacuum energy that drives the dS expansion. The scalar potential is simply $ V(\phi)=\frac12 m^2\phi^2$.
We focus on the case where the scalar field is in complementary series ($0<m<3H/2$) and take the limit  $V_0\gg V(\phi)$.
The naive expectation is that, as long as the vacuum energy is much more dominant, one can treat this quantum field as a spectator in exact dS.
We shall examine this statement in the following analysis.

Let's first derive the no-boundary instanton solution of the massive scalar field. The equation of motion for the zero-mode is given by
\be
\phi''(\tau) + 3\tanh\tau \phi'(\tau) + \frac{m^2}{H^2}\phi (\tau)=0~.
\ee
Two boundary conditions are needed to fix its solution. At the South Pole, regularity requires that $\phi'=0$, which leads to $\phi(\tau)=\phi_{\SP}F(\tau)$ with
\begin{equation} \label{2F1}
F(\tau)={}_2F_1\!\left(\Delta_+,\Delta_-;2;\frac{1+i\sinh \tau}{2}\right) ~~~~~{\rm and} ~~~~~\Delta_{\pm}=\frac32\pm \nu~,~~\nu=\sqrt{\frac94-\frac{m^2}{H^2}}~.
\end{equation}
Then the overall amplitude is determined by $\phi(\tau_0)=\phi_0$ at the future boundary, where the final field value $\phi_0$ should be real.
Without loss of generality, we choose $\phi_0>0$.
Thus, we find
\be
\phi(\tau)=\phi_0\frac{F(\tau)}{F(\tau_0)} .
\ee
This scalar field solution has been studied in \cite{Hartle:2008ng}.
One important thing to notice is that, since we impose $\phi_0$ to be real, field values before $\tau_0$, including both $\phi_\SP$ and $\phi_*$, are complex. This nontrivial property is caused by the Euclidean preparation of the HH state.

In the Lorentzian evolution, we are particularly interested in the late-time behaviour of the scalar field. After the turning point $\tau_*$, there is an intermediate stage, where the spatial curvature is important. This stage is less important for the following analysis, and we simply assume that after some time $\tau_m\gtrsim \mathcal{O}(1)$ the scalar field is governed by its late-time behaviour.
The detailed derivation is presented in Appendix, while we just collect the main results here.
The scalar field $\phi(t)$ can be decomposed into real and imaginary parts
\begin{equation}
\phi(\tau)=\phi_R(\tau)+i \phi_I(\tau)~.
\end{equation}
Then the approximated solutions in the late-time regime $\tau \in \left(\tau_m,\tau_0\right] $ are given by
\begin{align}  \label{Rephi}
\phi_R(\tau) &=\phi_0 e^{\Delta_-\tau_0} e^{-\Delta_-\tau}~, \\
\phi_I(\tau)&= \phi_0 e^{\Delta_-\tau_0} \rho(\nu)\left(-e^{-\Delta_+\tau} + e^{-2\nu\tau_0}e^{-\Delta_-\tau}\right)~,~~{\rm with}~ \rho(\nu) \equiv \frac{\pi \Gamma(\Delta_+)}{\nu \Gamma(\nu)^2 \Gamma(\Delta_-) }
~. \label{Imphi}
\end{align}
The coefficients are derived using $\phi(\tau_0)=\phi_0$ and the matching with the hypergeometric solution in \eqref{2F1}.
We see that the real part is the leading fall-off of the massive scalar and approaches $\phi_0$ on the boundary. The imaginary part is mainly controlled by the $\Delta_+$ fall-off with an endpoint correction that ensures $\phi_I(\tau_0)=0$.
For later convenience, this solution also gives us the transfer relation between $\phi_0$ and $|\phi_*|$, the modulus of the field at the turning point 
\be \label{transfer}
|\phi_*| \simeq \frac{\pi \Gamma\(\frac{3}{2}+\nu\)}{4\Gamma\(\frac{5}{4}-\frac{\nu}{2}\)\Gamma\(\frac{5}{4}+\frac{\nu}{2}\)\Gamma(\nu)} \phi_0 e^{\Delta_-\tau_0}
\ee

Note that when deriving the  analytic solution of this no-boundary instanton, we have only assumed $V(\phi)\ll V_0$. This differs from the no-boundary slow-roll approximations developed by Maldacena \cite{Maldacena:2024uhs} and Janssen \cite{Janssen:2024vjn}. For $m\simeq H$, the slow-roll condition is violated as $\eta_V = \mpl^2(V''/V_0)\simeq \mathcal{O}(1)$, but for light scalars with $m\ll H$, we are in the slow-roll regime and the result agrees with the ones in \cite{Maldacena:2024uhs,Janssen:2024vjn}.

\section{Complex Spacetime}

The scalar field evolution above leads to a small but complex correction to the scale factor of the dS metric. In particular, we parametrise it into the real and the imaginary pieces
\begin{equation}
a(\tau)=\frac{1}{H}\cosh(\tau)\left[1+g(\tau)\right]~,~~~~{\rm with}~g(\tau)=g_R(\tau)+i g_I(\tau)~.
\end{equation}
We can use the Friedmann equation
$
3\mpl^2 \left[ \left({\dot a}/{a}\right)^2 + {1}/{a^2} \right] = \frac{1}{2}\dot\phi^2 + V_0 + \frac{1}{2} m^2 \phi^2 $ to compute this backreaction.
We work in the regime $|g|\ll 1$, where the above equation can be expanded. At the 0th order of $g$, it simply gives $3\Mpl^2H^2=V_0$. The linear order expansion leads to 
\be \label{Friedmann}
\dfrac{\rm d}{\rm d\tau}\(\frac{g(\tau)}{\tanh\tau}\) 
= \frac{\phi'^2+\frac{m^2}{H^2}\phi^2 }{12\mpl^2\tanh^2\tau}~.
\ee
We are mainly interested in the late-time behaviour of the imaginary part $g_I(\tau)$ along the real time axis in the default contour. Using the scalar field solutions \eqref{Rephi} and \eqref{Imphi}, we derive its expression in terms of $|\phi_*|$
\begin{align} \label{gI}
g_I(\tau) 
&= \beta(\nu) \frac{|\phi_*|^2}{\mpl^2} e^{-3 \tau} 
\left[ \frac{16m^2}{9H^2} \(1-e^{-3(\tau_0-\tau)}\) - {4}\(e^{-2\nu(\tau_0-\tau)}-e^{-3(\tau_0-\tau)}\) \right]  ,
\end{align}
with the coefficient given by 
\be \label{beta}
\beta(\nu)\equiv \frac{1}{2\nu} \frac{\Gamma\( \frac{5}{4}-\frac{\nu}{2}\)\Gamma\( \frac{5}{4}+\frac{\nu}{2}\)}{\Gamma\( \frac{3}{4}-\frac{\nu}{2}\)\Gamma\left( \frac{3}{4}+\frac{\nu}{2}\right)} .
\ee
We can also rewrite $g_I$ in terms of the boundary field value $\phi_0$. This expression and the detailed derivation are left in Appendix.
As we see, the imaginary correction to the scale factor vanishes at  $\tau_0$, and it decays in the late-time limit away from the endpoint
$
g_I(\tau) \simeq \beta(\nu) \frac{16m^2|\phi_*|^2}{9\mpl^2 H^2} e^{-3 \tau}
$.
Note that in addition to its exponential decay, the prefactor of this correction term is also highly suppressed, as we work in the regime $\frac{1}{2}m^2\phi^2\ll V_0$. Naively, one would think that the imaginary piece is negligible. However, in the following we shall show that the correction \eqref{gI} is key to the KSW bound and leads to nontrivial consequences about the convergence of QFT path integrals.

As a consistency check, we also take a look at the light mass approximation with $m\ll H$. Then the imaginary correction becomes
$g_I \simeq  \frac{32}{9}\epsilon_* e^{-3\tau}$
with $\epsilon_* \equiv (\mpl^2/2) \left( V'(\phi_*)/V_0\right)^2$, which reproduces the result of the slow-roll approximation in \cite{Maldacena:2024uhs,Janssen:2024vjn}.

\section{A KSW Bound}
QFT path integrals on a complex spacetime background are not always well-defined.
The Kontsevich–Segal–Witten (KSW) criterion is a proposed condition on the allowability of complex geometries. 
It states that a complex metric is allowed only when the path integral of $p$-form fields on this metric is convergent \cite{Kontsevich:2021dmb, Witten:2021nzp}.
The concrete criterion can be formulated as follows:
we choose spacetime coordinates to be real and leave the metric complex; then if we diagonalise the metric to $g_{\mu\nu}=\lambda_\mu\delta_{\mu\nu}$, it needs to satisfy
$\sum_\mu|\arg\lambda_\mu|<\pi$,
such that any QFT path integral can be well-defined.\footnote{It remains less clear what are the general implications of the KSW violation and there exist counterexamples in literature \cite{Maldacena:2019cbz,Chen:2023hra,Caminiti:2026efx}. For the no-boundary geometry, it can be shown that once the KSW criterion is violated, the simplest HH saddle cannot support convergent path integrals and thus QFT is no longer well-defined. One possible consequence is that the $\Psi_{\rm WFU}$ would evolve to a new saddle, but at the moment we have no clue about it.}

For the no-boundary geometry, the time variable $\tau$ in general is complex. We can parametrise a contour $\gamma$ in the complex time plane as $\tau(u)=u+i\sigma(u)$, with $u\in (0,\ell)$ being real and positive. This can be any curve in the complex $\tau$ plane that connects the South Pole to the future boundary at $\tau_0$.
Then in terms of the real time coordinate $u$, the complex metric now becomes
\begin{equation}
\dd s^2=\frac{e^{i\pi}}{H^2}\left[1+i\sigma'(u)\right]^2\dd u^2
+a(u+i\sigma)^2\dd\Omega_3^2.
\end{equation}
The KSW criterion leads to $\arg \tau'(u) + \arg a(\tau)^3<0$, or equivalently
\be \label{ksw2}
\Imag \left[  \tau'(u)   a(\tau)^3 \right] <0~.
\ee
This is a pointwise condition that should always be satisfied along the curve $\gamma$. When the condition \eqref{ksw2} is saturated everywhere, it defines an extremal curve $\gamma_e$. For exact dS with the HH geometry, one finds that at late times $u\gg 1$ with small positive $\sigma$, the extremal curve has $\sigma\propto e^{-3u}$. Thus, $\gamma_e$ approaches the real time axis asymptotically from the upper-half plane but never crosses it. In this case, for arbitrarily long duration of the dS expansion, we can always find KSW-allowable contours connecting the South Pole to the endpoint.
The situation becomes more subtle when we take into account the metric with small but complex corrections.
The extremal curves cross the real axis at certain times $\tau_{\rm max}$, as shown in the studies of slow-roll inflation \cite{Lehners:2021mah,Hertog:2023vot,Lehners:2023pcn,Maldacena:2024uhs,Janssen:2024vjn}.
This means that for a given inflaton potential, there exists a maximum duration, beyond which one can no longer find a KSW-allowable contour.

Now we apply the KSW analysis to the studies of QFT in dS.
Instead of solving the extremal curve explicitly, we follow another approach to derive the bound on the imaginary correction to the scale factor.
From \eqref{ksw2}, there is an integrated allowability condition
\be \label{Iksw}
I_{\rm KSW} (\tau_0) \equiv 
\int_0^\ell \dd u \Imag \left[  \tau'(u)   a(\tau)^3 \right]
=    \Imag\int_{\tau_\SP}^{\tau_0}\dd {\tau} a(\tau)^3 <0~.
\ee
This is a necessary condition, i.e.,  if this condition is satisfied, there exists an allowable contour connecting the South Pole and the endpoint; if \eqref{Iksw} is violated, then no contour deformation can make the KSW criterion hold everywhere.
This integral $I_{\rm KSW}$ was first proposed in \cite{Janssen:2024vjn}, which shows that
the points on the extremal curve have $I_{\rm KSW}(\tau[\gamma_e])=0$.

Next, we can substitute the analytic solution of our no-boundary instanton into this allowability condition. 
Let's consider the default contour with the Euclidean segment from $\tau_{\rm SP}$ to $\tau_*=0$ and then the Lorentzian evolution along the real axis until the endpoint $\tau_0$.
The computation of the above integral can be separated into two pieces
$I_{\mathrm{KSW}}(\tau_0)=I_E+I_L(\tau_0)$.
The Euclidean part is given by
$
I_E=\Imag\int_{{i\pi}/{2}}^0\dd \tau\,a(\tau)^3\simeq -{2}/{(3H^3)}
$.
The Lorentzian contribution can be further separated into the intermediate and late-time parts
\be 
I_L(\tau_0)= {\int_0^{\tau_m}\dd \tau\,\Imag a(\tau)^3}
+{\int_{\tau_m}^{\tau_0}\dd \tau\,\Imag a(\tau)^3} .
\ee
Since this integration is along the real axis, we take $\Imag$ inside the integral and have $\Imag a^3\simeq 3a_{\rm dS}^3g_I$. 
For the late-time regime, we can use the imaginary correction in \eqref{gI}.
Notice that, although $g_I$ decays exponentially, the integrand becomes a constant because of the exponential expansion of the spatial volume.
Thus, the late-time piece of the Lorentzian integral contributes
\be
{\int_{\tau_m}^{\tau_0}\dd \tau\,
\frac{3}{8H^3}e^{3\tau} g_I(\tau)} = \frac{2|\phi_*|^2}{3H^3\mpl^2}\beta(\nu) \frac{m^2}{H^2} \Big[ \tau_0 + \mathcal{O}(1)\Big]~.
\ee
Here the leading contribution is a secular one that grows linearly with $\tau_0$.
The intermediate stage from the turning point to $\tau_m\gtrsim \mathcal{O}(1)$ is controlled by the spatial curvature, and only contributes to extra  $\mathcal{O}(1)$ non-secular term.
In the end, the KSW allowability condition becomes
\begin{equation}
 I_{\mathrm{KSW}}\simeq-\frac{2}{3H^3}
+\frac{2|\phi_*|^2}{3H^3\mpl^2}\beta(\nu) \frac{m^2}{H^2}\Big[\tau_0 + \mathcal{O}(1) \Big]<0.
\end{equation}
Using the number of efolds from the turning point to the end $N = \ln \cosh\tau_0 \simeq \tau_0-\ln2$, we find the following bound
\begin{eBox}\begin{equation} \label{bound}
\frac{|\phi_*|}{\Mpl} \sqrt{N} <\frac{H}{m\sqrt{\beta(\nu)}} ,
\end{equation}
\end{eBox}
where $\beta(\nu)$ is given in \eqref{beta}. This is the main result of the paper, which shows that the size of the scalar zero-mode and the duration of the dS expansion cannot be large at the same time.
In the physical sense, $\phi_*$ defined at the turning point depends on the particular choice of the default contour. The real physical field value should be $\phi_0$ on the boundary. Then using the transfer relation \eqref{transfer}, the KSW bound can be expressed as
\begin{equation} \label{bound0}
\frac{\phi_0}{\Mpl}e^{\Delta_- \cdot N}\sqrt{N}< \frac{2^{2-\Delta_-}H}{m\sqrt{\rho(\nu)}}~,
\end{equation}
where $\rho(\nu)$ is introduced in \eqref{Imphi}.

Let's try to understand what happens in the above computation. As the imaginary correction $g_I$ in \eqref{gI} is tiny, we may naively expect that its effect is negligible. However, in the allowability condition, the integral actually refers to the imaginary part of the spacetime volume $I_{\rm KSW}\propto \Imag \int d^4x \sqrt{-g}$.\footnote{In this sense, $I_{\rm KSW}<0$ is basically the convergence condition for a constant 0-form field path integral. Also note that here the path integral convergence should still refer to the real probe $p$-form fields, instead of the (complex) scalar zero-mode, which is part of the saddle-point solution.} Thus, the exponential decay of $g_I$ is compensated by the spatial expansion; while its small prefactor is overcome by the accumulative contribution from the long duration. Due to these facts, it becomes relatively easy to violate the criterion if the expansion lasts long enough.

In summary, the derivation of the KSW bound works in the following way.
For a given potential, since we already have required regularity at the South Pole, the full solution of the no-boundary instanton is fixed once we have the boundary condition $\phi(\tau_0)=\phi_0$. 
That is to say, we need the final field value $\phi_0$ and the duration of dS expansion $N$ to specify this boundary condition.
Then only when $\phi_0$ and $N$ satisfy the bound \eqref{bound0}, this HH saddle is allowed. 

The result can be interpreted as follows. In general, the WFU gives us a probability distribution of the final field value $P[\phi_0]$, which is Gaussian in the free theory computation here. For nonzero $\phi_0$, the KSW bound imposes an upper limit on the duration of the dS expansion, or equivalently a bound on the spatial curvature of the Universe 
$|\Omega_{K,0}|\gtrsim \exp{\left[ -2\mpl^2H^2/\beta(\nu)m^2|\phi_*|^2 \right]}$.
If we fix $N$, then the bound \eqref{bound0} shows that the probability distribution is physically reasonable only within a certain range of $\phi_0$. The longer the duration, the narrower the field range would become. Beyond this range, the corresponding no-boundary instanton is no longer allowed.

\begin{figure}[t]
\centering\includegraphics[width=0.56\linewidth]{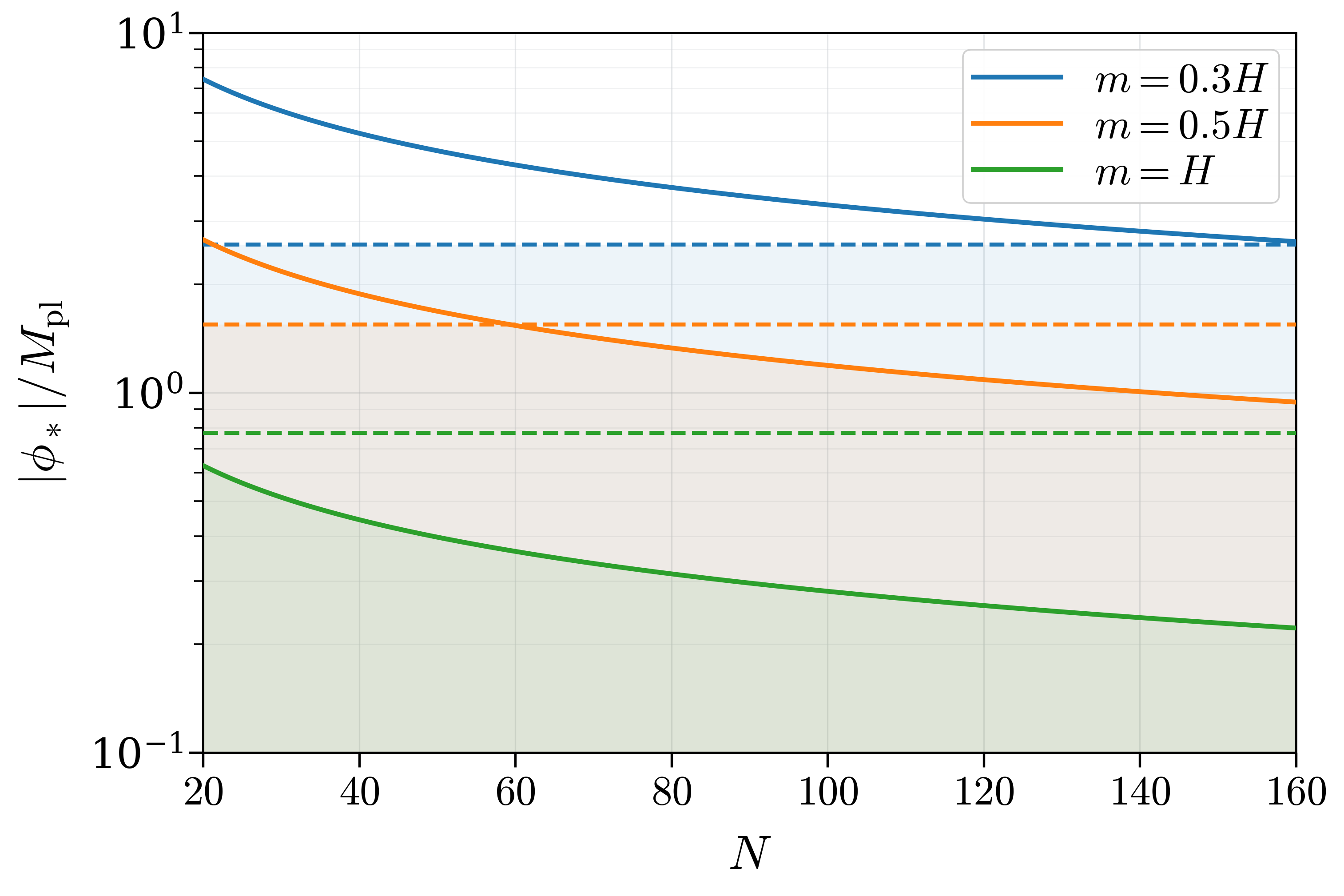}
\caption{KSW bound for different masses. The dashed lines correspond to the VED bound, with $r_*=0.1$ chosen for illustration. The shaded regions are allowed by both bounds. As we see, the KSW bound becomes stronger for longer dS duration and heavier mass.}\label{fig:bounds}
\end{figure}

\section{Discussions}

Now let's consider the implications of the KSW bound. As the expression is simpler in terms of $\phi_*$, we shall use \eqref{bound} in the following discussion. Similar analysis can be made for the bound on $\phi_0$.
We first notice that in our setup there is another bound given by the condition of vacuum-energy-domination (VED).
It can be phrased that the initial energy fraction of the scalar field at the turning point should be small
\begin{equation}
r_*\equiv\frac{\frac12m^2|\phi_*|^2}{V_0}
=\frac{m^2|\phi_*|^2}{6\Mpl^2H^2}\ll1~.
\end{equation}
This is the naive condition of negligible gravitational backreaction which basically ensures that the spacetime geometry remains close to dS and our analytic computation of the no-boundary instanton is valid.
We can rewrite the KSW bound \eqref{bound} in terms of $r_*$, and make the explicit comparison of the two (also see Figure \ref{fig:bounds})
\be
{\text{VED}}: ~  
 r_* \ll 1 ~~~~~~~~~~~~~~~~~~
{\text{KSW}}: ~ {6\beta(\nu)} N r_* < 1 .
\ee
There are three different cases.
For short duration $6\beta N\lesssim1$, satisfying the VED bound automatically ensures the KSW one. Thus, the backreaction on the complex metric is under control, but we cannot reproduce the flat slicing QFT with BD vacuum with this limited number of efolds.
If $6\beta N\gg1$, there is a parametric range $
{1}/{(6\beta N)}\lesssim r_*\ll1 $
where spacetime is close to dS, but the no-boundary saddle is not allowed. Thus, for a sufficiently long duration, there does not exist a HH saddle where convergent QFT path integrals can be well-defined.
The only scenario that can be parametrically okay is one with a long but finite duration satisfying $r_*<1/(6\beta N)\ll 1$.
Then the KSW bound \eqref{bound} places a constraint on the size of the scalar zero-mode which is much smaller than the VED bound.

An extremal case that can be interesting is when we take a sufficiently long duration.
For simplicity, here we look at the light-mass limit with $m\ll H$. If the number of efolds becomes comparable to the dS entropy  $3\beta N\simeq S_{\rm dS} \equiv 8\pi^2\Mpl^2/H^2$, then the KSW bound leads to $\phi_*^2 < \sigma^2_* \equiv {3H^4}/{8\pi^2 m^2}$, which is the Gaussian width of the light scalar at the turning point. This seems to indicate that the duration of dS cannot be longer than $S_{\rm dS}/3\beta$. It would be interesting to understand the possible connection with the entropy bound in the dS information paradox, which suggests that the semi-classical description of dS breaks down for $N\gtrsim S_{\rm dS}$ \cite{Arkani-Hamed:2007ryv,Teresi:2021qff,Mirbabayi:2023vgl}.

In the end, let's get back to the original question about two wavefunctions in cosmology. 
In \eqref{relation}, two assumptions are made to build this connection: the decoupling of gravity in the semi-classical approximation and the long duration of dS expansion.
Now we have seen that it is {\it difficult} to satisfy both at the same time. 
In general, the KSW bound indicates that the effects of (complex) spacetime arise much earlier than the naive expectation. Once the Euclidean preparation of the initial state is taken seriously, the smallness of the stress-energy backreaction itself may not guarantee the existence of well-defined QFT on the corresponding saddle.
As a proof of concept, the analysis shows that additional care is required to reproduce $\Psi_{\rm QFT}$ in dS flat slicing with BD vacuum.

The case study in this work only scratches the surface, and certainly there are multiple interesting directions that deserve deep investigation. It would be interesting to consider more general QFT to assess how generic the KSW bound could be. One straightforward extension is the massive scalar in principal series. Another example is interacting scalars, such as $\lambda\phi^4$, where new approximations may be needed to derive the no-boundary instanton.
Meanwhile, the KSW bound for now only concerns the zero-mode of scalar field.  
It remains unclear whether a similar bound would apply to fluctuations. If we consider super long wavelength fluctuations, like in stochastic inflation, we may wonder whether the amplitudes of these long modes are also constrained. 
Given that both the no-boundary instanton and stochastic formalism leads to the same probability distribution \cite{Maldacena:2024uhs}, there may be deeper connections between the two descriptions.
We leave these fascinating questions for future exploration.

\vskip6pt
\paragraph{Acknowledgements} 

We wish to thank Sebasti\'an C\'espedes, Alex Farren, Oliver Janssen, Jean-Luc Lehners, Gordon Lee, Enrico Pajer, Guilherme Pimentel, Guanhao Sun for helpful discussions and comments. We also acknowledge the help of ChatGPT with parts of the computations and analysis, while DGW takes full responsibility for the correctness of the results.
DGW is supported by GRF projects 16306425 and 16308926 from the Research Grants Council of Hong Kong, and Stephen Hawking Centre for Theoretical Cosmology in Cambridge.

\appendix

\section{Complex Solutions}

In this Appendix, we present a detailed derivation of massive spectator scalar dynamics in the no-boundary geometry and the complex corrections to the spacetime metric.

Let's first derive the real and imaginary parts of the massive scalar in the late-time limit. The hypergeometric function in the solution \eqref{2F1} has the following two asymptotics
\be
\lim_{\tau\rightarrow \infty} F(\tau)= C_+ e^{i\pi \Delta_+ /2 } e^{-\Delta_+ \tau} + C_- e^{i\pi \Delta_- /2 }  e^{-\Delta_- \tau}~,
\ee
which has the fast ($+$) and slow ($-$) modes with the coefficients
\be
C_{\pm} = 4^{\Delta_\pm} \frac{\Gamma\(\pm (\Delta_- - \Delta_+)\)}{\Gamma(\Delta_\mp)\Gamma(2-\Delta_\pm)}~.
\ee
For $\phi(\tau) =\phi_R(\tau) +i \phi_I(\tau) $, we also need to take into account the phase initially set up by the complex $\phi_{\rm SP}$. This phase can be fixed by requiring that $\phi_R$ is given by the slow mode in the late-time limit and $\phi_I$ vanishes at $\tau_0$. To do this, we parametrise the solution of $\phi(\tau)$ as 
\be
\phi(\tau) = A e^{-\Delta_-\tau} + B e^{-\Delta_+\tau}~.
\ee
As the slow mode should approach to $\phi_0$ at $\tau_0$, its coefficient is fixed by
\be
A=\phi_0e^{\Delta_-\tau_0}~.
\ee
Then the coefficient of the fast mode is also determined
\be
B= e^{i\pi\nu}\frac{C_+}{C_-}A = \( \cos \pi\nu + i\sin\pi\nu \) \frac{C_+}{C_-}A~.
\ee
In order to have $\phi_I(\tau_0)=0$, we further introduce a phase parameter $\gamma_0$ to rotate $\phi(\tau)$ as $\phi \rightarrow \phi e^{i\gamma_0}$.
By imposing $\phi(\tau_0)$ to be real, we fix 
\be
\tan \gamma_0 = - \frac{\sin\pi\nu (C_+/C_-)e^{-\Delta_+\tau_0}}{e^{-\Delta_-\tau_0} + \cos \pi\nu (C_+/C_-)e^{-\Delta_+\tau_0} } ~~~ \Rightarrow ~~~ \gamma_0 \simeq -\sin\pi\nu (C_+/C_-) e^{-2\nu\tau_0}~.
\ee
In the end, the scalar zero-mode has the following solution in the late-time limit
\be \label{philate}
\phi(\tau) \simeq \phi_0 e^{\Delta_-\tau_0} \left[ e^{-\Delta_-\tau} + i \sin\pi\nu \frac{C_+}{C_-}\left(e^{-\Delta_+\tau} - e^{-2\nu\tau_0}e^{-\Delta_-\tau}\right) \right] ~,
\ee
which leads to the results in \eqref{Rephi} and \eqref{Imphi}, with $\rho(\nu)$ there given by $\rho(\nu)=-\sin\pi\nu (C_+/C_-)$.
Here we also derive the transfer relation \eqref{transfer} between $\phi_*$ and $\phi_0$
\be
\phi_* = \phi_0 \frac{F(0)}{F(\tau_0)} \simeq \frac{\sqrt{\pi} / \left(\Gamma(\frac{5}{4}-\frac{\nu}{2})\Gamma(\frac{5}{4}+\frac{\nu}{2})\right)}{ C_- e^{i\pi \Delta_- /2 }  e^{-\Delta_- \tau_0} }\phi_0
= \frac{\pi \Gamma(\frac{3}{2}+\nu) e^{-i\pi \Delta_- /2 } }{4 \Gamma(\frac{5}{4}-\frac{\nu}{2})\Gamma(\frac{5}{4}+\frac{\nu}{2}) \Gamma(\nu) } \phi_0 e^{\Delta_- \tau_0} .
\ee

With the above solution, we move to compute the correction $g(\tau)$ to the scale factor. Starting from the linearised Friedmann equation \eqref{Friedmann}, we find
the imaginary part is given by
\be \label{gI2}
g_I(\tau) = - \tanh\tau \int^{\tau_0}_{\tau} d\tau'
\frac{\phi_R'\phi_I'+\frac{m^2}{H^2}\phi_R\phi_I }{6\mpl^2\tanh^2\tau'}~.
\ee
For the KSW analysis, we are mainly interested in its late-time behaviour, and thus we can use the scalar field solution in \eqref{philate} and get
\be
\phi_R'\phi_I'+\frac{m^2}{H^2}\phi_R\phi_I 
\simeq A^2 \sin\pi\nu \frac{C_+}{C_-} \left[2\frac{m^2}{H^2} e^{-3\tau} -3\Delta_- e^{-2\nu\tau_0} e^{-2\Delta_-\tau} \right]~.
\ee
Substituting the above result into \eqref{gI2}, we find the imaginary correction in terms of $\phi_0$
\be
g_I(\tau) = - \phi_0^2 \frac{\sin\pi\nu}{\mpl^2} \frac{C_+}{C_-} e^{2\Delta_-\tau_0 -3 \tau_0} 
\left[ \frac{m^2}{9H^2} \(e^{-3(\tau-\tau_0)}-1\) - \frac{1}{4}\(e^{-2\Delta_-(\tau-\tau_0)}-1\) \right] .
\ee
Using the transfer relation \eqref{transfer}, we get \eqref{gI}, with $\beta(\nu)$ there given by $\beta(\nu) = \rho(\nu)\phi_0^2 e^{2\Delta_-\tau_0}/|\phi_*|^2$.

\bibliographystyle{utphys}
\bibliography{references.bib}
\end{document}